\documentclass[aps,11pt,preprintnumbers,nofootinbib,floatfix]{revtex4}

\usepackage{subfigure}
\usepackage{multirow}
\usepackage{amsmath}

\usepackage{amssymb}
\usepackage{graphicx}

\begin{document}

\title{Electromagnetic response of ModMax holographic superconductors with backreaction}

\author{Tran N. Hung}
\email{hung.tranngoc@phenikaa-uni.edu.vn}  
\affiliation{Phenikaa Institute for Advanced Study, Phenikaa University, Yen Nghia, Hanoi 12116, Vietnam}

\begin{abstract}
We investigate a holographic superconductor based on ModMax nonlinear electrodynamics, incorporating gravitational backreaction. For a purely electric background, we find that the critical temperature decreases monotonically with increasing the backreaction parameter, confirming that stronger gravity suppresses the superconducting instability. Furthermore, increasing the ModMax parameter leads to a further reduction in the critical temperature. Although the homogeneous optical conductivity is equivalent to that of the Maxwell-scalar theory under a parameter rescaling, nonlinear ModMax effects remain observable in the finite-momentum transverse response. In particular, introducing finite spatial momentum broadens the delta function contribution into a pronounced low-frequency peak. Moreover, the imaginary part of the conductivity retains its low-frequency divergence while exhibiting an approximately temperature independent positive shift. This shift reflects the contribution of static transverse magnetic screening, weighted by a characteristic ModMax factor.
\end{abstract}

\maketitle

\section{Introduction}

The AdS/CFT correspondence, which provides a concrete realization of the holographic principle, was first proposed by Maldacena ~\cite{Malda1998}. It conjectures a duality between a strongly coupled quantum field theory and a gravitational theory in a higher-dimensional spacetime. This correspondence provides a framework in which strongly coupled field theories, which are generally difficult to investigate using conventional perturbative methods, can be studied through their gravitational duals, which may admit a classical description under appropriate conditions. This interesting feature has attracted considerable attention in both high-energy physics and condensed matter physics.

Holographic superconductors have emerged as an important application of the AdS/CFT correspondence, providing a theoretical framework for investigating strongly coupled superconducting phases and phenomena relevant to high-temperature superconductivity \cite{Haho2008,Hahe2008}. In this framework, superconductivity is described by the condensation of a charged scalar field in the bulk spacetime, which corresponds to the spontaneous breaking of the global $U(1)$ symmetry in the dual boundary field theory \cite{Haho2008}. Following the pioneering works of Hartnoll, Herzog, and Horowitz, numerous studies have explored holographic superconductors and extended the applications of gauge/gravity duality to various strongly correlated systems in condensed matter physics \cite{Horo2009,Herz2010,Flpp2011,Mops2009,Chen2010,Nirt2010,Sian2010}.

Most holographic superconductor models have been constructed using Maxwell electrodynamics to describe the gauge field dynamics in the bulk spacetime \cite{Qiao2020,Manao2009,Naok2022,Fgro2010,Wahl2020,Xuwq2024,Swve2022,Luwumi2020,Rai2015}. Although this framework provides a simple description of holographic superconducting phenomena, its linear electromagnetic field equations do not account for nonlinear interactions between electromagnetic fields. Such nonlinear effects may become relevant in strong field regimes or when effective corrections to the electromagnetic sector are taken into account. Nonlinear electrodynamics (NLE) therefore provides a natural extension of the Maxwell framework by introducing more general interactions through nonlinear functions of the electromagnetic field. Various nonlinear electrodynamics models, including Born–Infeld \cite{Jich2010,Garo2012,Shea2016,Yaji2013,Ghga2016,Rous2024}, power-Maxwell \cite{Jing2016,Jipa2011,Assh2020}, logarithmic \cite{Zhay2024,Shas2018,Yaya2021}, and other forms of nonlinear electromagnetic theories \cite{Hung2025,Chen2026}, have been extensively investigated in the context of holographic superconductivity. 

Among these models, ModMax electrodynamics is particularly interesting because it provides a nonlinear extension of Maxwell theory that preserves both conformal invariance and electromagnetic duality \cite{Band2020,Krug2021}. Characterized by a dimensionless parameter $\gamma$, the ModMax theory continuously recovers standard Maxwell electrodynamics in the limit $\gamma\rightarrow0$. These properties make ModMax an attractive framework for studying the effects of nonlinear electromagnetic interactions on holographic superconductors while retaining the important symmetry properties of the original Maxwell theory.

Motivated by these properties, we investigate holographic superconductors in ModMax electrodynamics, taking into account the effects of gravitational backreaction. We focus on a purely electric background and examine how the nonlinear parameter $\gamma$ influences the formation of the scalar condensate and the superconducting phase transition. In particular, we employ both the Sturm-Liouville variational approach and direct numerical integration of the equations of motion to determine the critical temperature and analyze its dependence on the backreaction and ModMax parameters. We further investigate the optical conductivity to explore the electromagnetic response of the superconducting phase. While the homogeneous response can be related to that of the Maxwell-scalar theory through an appropriate field redefinition, the finite-momentum transverse response provides a more direct probe of the nonlinear electromagnetic effects. We pay particular attention to the low-frequency behavior of the conductivity and the contribution of static transverse magnetic screening.

This paper is organized as follows. In Section II, we present the holographic setup in ModMax electrodynamics, including the action, equations of motion, and boundary conditions. Section III is devoted to the superconducting phase transition. In particular, Subsection III.A investigates the critical temperature and its dependence on the ModMax and gravitational backreaction parameters, while Subsection III.B examines the critical behavior of the condensate and determines the corresponding critical exponent. In Section IV, we study the electromagnetic response of the holographic superconductor. Subsection IV.A focuses on the homogeneous optical conductivity, Subsection IV.B investigates the finite-momentum transverse response, and Subsection IV.C presents the corresponding numerical results and their physical implications. Finally, Section V summarizes our main findings and presents our conclusions.

\section{Holographic setup in ModMax electrodynamics}
The action describing the ModMax theory coupled to a charged scalar field in four-dimensional spacetime is given by
\begin{eqnarray}
    \mathcal{S}=\frac{1}{2\kappa^2}\int d^4 x\sqrt{-g}[R-2\Lambda+2\kappa^2\mathcal{L}_{\textit{matter}}],
\end{eqnarray}
where $\kappa^2=8\pi G$, with $G$ denoting Newton's gravitational constant, and $\Lambda$ is a negative cosmological constant given by
\begin{eqnarray}
    \Lambda=-\frac{3}{l^2},
\end{eqnarray}
where $l$ is the AdS curvature radius.

The matter Lagrangian consists of the ModMax nonlinear electrodynamics term and a charged scalar field contribution
\begin{eqnarray}
    \mathcal{L}_{\textit{matter}}=\mathcal{L}_{ModMax}-(D_{\mu}\psi)^{*}D^{\mu}\psi-m^2\psi^*\psi,
\end{eqnarray}
where $D_{\mu}=\nabla_{\mu}-iqA_{\mu}$ is the gauge covariant derivative, with $q$ and $m$ denoting the charge and mass of the scalar field, respectively. The ModMax Lagrangian is defined as \cite{Band2020}
\begin{eqnarray}
    \mathcal{L}_{ModMax}=S\cosh\gamma+\sqrt{S^2+P^2}\sinh\gamma,
\end{eqnarray}
where $\gamma$ is a dimensionless parameter characterizing the nonlinear electrodynamics. We restrict ourselves to $\gamma\geq 0$, as required by the causality and unitarity conditions.

The two independent Lorentz-invariant electromagnetic scalars are defined as
\begin{eqnarray}
    S=-\frac{1}{4}F_{\mu\nu}F^{\mu\nu},\quad P=-\frac{1}{4}F_{\mu\nu}(\star F^{\mu\nu}),
\end{eqnarray}
where $F_{\mu\nu}=\partial_{\mu}A_{\nu}-\partial_{\nu}A_{\mu}$ is the electromagnetic field-strength tensor, and $\star F^{\mu\nu}$ denotes its Hodge dual. 

Varying the action with respect to the metric, we obtain the Einstein field equations
\begin{eqnarray}
    R_{\mu\nu}-\frac{1}{2}g_{\mu\nu}R-\frac{3}{l^2}g_{\mu\nu}=\kappa^2T_{\mu\nu},
\end{eqnarray}
where the stress-energy tensor of the matter fields is given by
\begin{eqnarray}
    T_{\mu\nu}&=&\mathcal{L}_S F_{\mu\rho}F^{\;\rho}_{\nu}+g_{\mu\nu}(\mathcal{L}_{ModMax}-\mathcal{L}_P P)\nonumber\\
    &&-g_{\mu\nu}|D\psi|^2-g_{\mu\nu}m^2|\psi|^2+\left[(D_{\mu}\psi)^* D_{\nu}\psi+(D_{\nu}\psi)^* D_{\mu}\psi\right].
    \label{eqn:stress}
\end{eqnarray}
We define the ModMax tensor as follows
\begin{eqnarray}
    G^{\mu\nu}\equiv-2\frac{\partial \mathcal{L}_{ModMax}}{\partial F_{\mu\nu}}=\mathcal{L}_S F^{\mu\nu}+\mathcal{L}_P\left(\star F^{\mu\nu}\right).
\end{eqnarray}
The equations of motion for the gauge and scalar fields are, respectively,
\begin{eqnarray}
    \nabla^{\nu}G_{\mu\nu}+iq\left[\psi^{*}(\nabla_{\mu}-iqA_{\mu})\psi-\psi(\nabla_{\mu}+iqA_{\mu})\psi^{*}\right]&=&0\label{eqn:phi_1},\\
    (\nabla_{\mu}-iqA_{\mu})(\nabla^{\mu}-iqA^{\mu})\psi-m^2\psi&=&0\label{eqn:psi_1}.
\end{eqnarray}
Here, $\mathcal{L}_S$ and $\mathcal{L}_P$ denote the derivatives of the ModMax Lagrangian with respect to $S$ and $P$, respectively. In this paper, we consider a purely electric ansatz, and hence
\begin{eqnarray}
    \mathcal{L}_S=e^{\gamma},\qquad \mathcal{L}_P=0.
\end{eqnarray}

We consider the following static and radially symmetric ansatz
\begin{eqnarray}
 ds^2=-f(r)e^{-\chi(r)}dt^2+\frac{dr^2}{f(r)}+r^2(dx^2+dy^2),\\
 A=\phi(r)dt,\qquad \psi=\psi(r).
\end{eqnarray}

Substituting the above ansatz into the equations of motion, we obtain the following coupled differential equations for $\phi(r)$ and $\psi(r)$
\begin{eqnarray}
    \phi''(r)+\left[\frac{2}{r}+\frac{\chi'(r)}{2}\right]\phi'(r)-\frac{2q^2 e^{-\gamma}\psi(r)^2}{f(r)}\phi(r)=0,\label{eqn:phi1}\\
    \psi''(r)+\left[\frac{f'(r)}{f(r)}-\frac{\chi'(r)}{2}+\frac{2}{r}\right]\psi'(r)+\left[\frac{q^2\phi(r)^2 e^{\chi(r)}}{f(r)^2}-\frac{m^2}{f(r)}\right]\psi(r)=0,\label{eqn:psi1}\\
     \chi'(r)+2\kappa^2r\left[\psi'(r)^2+\frac{q^2 \phi(r)^2\psi(r)^2 e^{\chi(r)}}{f(r)^2}\right]=0,\label{eqn:chi_1}\\
     f'(r)+\frac{f(r)}{r}-\frac{3r}{l^2}+\kappa^2rf(r)\left[\psi'(r)^2+\frac{e^{\chi(r)+\gamma}\phi'(r)^2}{2f(r)}+\frac{m^2\psi(r)^2}{f(r)}+\frac{q^2e^{\chi(r)}\phi(r)^2\psi(r)^2}{f(r)^2}\right]=0\label{eqn:f_1}.
\end{eqnarray}
In the limit $\gamma\rightarrow 0$, the ModMax electrodynamics reduces to Maxwell electrodynamics, and the above equations recover the equations of motion for a holographic superconductor with gravitational backreaction in the standard Maxwell theory.

The coupled equations of motion admit the following rescaling invariance
\begin{eqnarray}
    \phi\rightarrow\lambda\phi,\quad \psi\rightarrow\lambda\psi,\quad q\rightarrow\lambda^{-1}q,\quad \kappa^2\rightarrow \lambda^{-2} \kappa^2.
\end{eqnarray}
By virtue of this invariance, we can set $q=1$ without loss of generality. Furthermore, we adopt units in which the AdS radius is $l=1$. To solve Eqs. \eqref{eqn:phi1} and \eqref{eqn:psi1}, we impose appropriate boundary conditions on the gauge and scalar fields at the event horizon ($r=r_h$) and at the asymptotic AdS boundary ($r\rightarrow\infty$).

At the horizon, the regularity of the fields, together with the condition $f(r_h)=0$, requires
\begin{eqnarray}
    \phi(r_h)=0,\quad f'(r_h)\psi'(r_h)-m^2\psi(r_h)=0.
\end{eqnarray}
For $m^2\neq 0$, the second condition can equivalently be written as
\begin{eqnarray}
\psi(r_h)=\frac{f'(r_h)\psi'(r_h)}{m^2}.
\end{eqnarray}
Near the asymptotic AdS boundary, the gauge and scalar fields behave as
\begin{eqnarray}
\phi(r)&=&\mu-\frac{\rho}{r}+\cdots,\\
\psi(r)&=&\frac{\psi_-}{r^{\Delta_-}}
+\frac{\psi_+}{r^{\Delta_+}}+\cdots,
\end{eqnarray}
where $\mu$ and $\rho$ are associated with the chemical potential and charge density of the dual conformal field theory, respectively. The coefficients $\psi_-$ and $\psi_+$ correspond to the source and expectation value of the condensation operator, respectively, in the standard quantization. To describe spontaneous condensation, we impose a vanishing source, $\psi_-=0$. Alternatively, the alternative quantization can be considered, in which $\psi_+=0$ and the expectation value is associated with $\psi_-$.

The scaling dimensions $\Delta_\pm$ are given by
\begin{eqnarray}
\Delta_\pm=\frac{3}{2}\pm\sqrt{\frac{9}{4}+m^2}.
\end{eqnarray}
The stability of the scalar field in the AdS$_4$ spacetime requires that its mass satisfy the Breitenlohner--Freedman bound \cite{Brei1982}
\begin{eqnarray}
m^2\geq-\frac{9}{4}.
\end{eqnarray}

To facilitate the numerical analysis, we introduce a new radial coordinate defined by $z=\frac{r_h}{r}$. Under this coordinate transformation, the asymptotic AdS boundary is mapped to $z=0$, while the event horizon is located at $z=1$. Consequently, the original semi-infinite radial interval $r\in[r_h,\infty)$ is transformed into the finite interval $z\in[0,1]$, which is more convenient for numerical integration. In the following, a prime denotes differentiation with respect to the new radial coordinate $z$. Applying this transformation to the equations of motion, we obtain
\begin{eqnarray}
    \phi''(z)+\frac{\chi'(z)}{2}\phi'(z)-\frac{2q^2 e^{-\gamma}r_{h}^2\psi(z)^2}{z^4f(z)}\phi(z)&=&0,\label{eqn:phi}\\
    \psi''(z)+\left(\frac{f'(z)}{f(z)}-\frac{\chi'(z)}{2}\right)\psi'(z)+\frac{r_{h}^2}{z^4}\left(\frac{q^2 e^{\chi(z)}\phi(z)^2}{f(z)^2}-\frac{m^2}{f(z)}\right)\psi(z)&=&0,\label{eqn:psi}\\
    \chi'(z)-2\kappa^2\left[z\psi'(z)^2+\frac{r_{h}^2q^2\phi(z)^2\psi(z)^2e^{\chi(z)}}{z^3f(z)^2}\right]&=&0,\label{eqn:chi}\\
    f'(z)-\frac{f(z)}{z}+\frac{3r_{h}^2}{l^2z^3}&&\nonumber\\
    -\kappa^2\left[zf(z)\psi'(z)^2+\frac{ze^{\chi(z)+\gamma}\phi'(z)^2}{2}+\frac{r_{h}^2m^2\psi(z)^2}{z^3}+\frac{q^2r_{h}^2\phi(z)^2\psi(z)^2e^{\chi(z)}}{z^3f(z)}\right]&=&0.\label{eqn:metricf}
\end{eqnarray}
Notably, the Hawking temperature in the new coordinate is
\begin{eqnarray}
    T=-\frac{f'(1)e^{-\chi(1)/2}}{4\pi r_h}.
\end{eqnarray}
The Hawking temperature corresponds to the physical temperature of the dual boundary field theory, provided that the time coordinate is properly normalized by imposing the asymptotic condition \cite{Hahe2008}
\begin{eqnarray}
    \lim_{r\rightarrow\infty}\chi(r)=0.
\end{eqnarray}

\section{Phase transition}
We now consider the system in the vicinity of the critical temperature $T_c$, where the scalar condensate becomes sufficiently small to allow for a perturbative treatment. We introduce a small expansion parameter $\epsilon$, defined as the expectation value of the condensation operator
\begin{eqnarray}
\epsilon\equiv\langle\mathcal{O}_\Delta\rangle,
\qquad \Delta=\Delta_{\pm}.
\end{eqnarray}
Near the critical temperature, the bulk fields can be expanded perturbatively in powers of $\epsilon$ as follows
\begin{eqnarray}
\psi(z)&=&\epsilon\psi_1(z)+\epsilon^3\psi_3(z)
+\epsilon^5\psi_5(z)+\cdots,\\
\phi(z)&=&\phi_0(z)+\epsilon^2\phi_2(z)
+\epsilon^4\phi_4(z)+\cdots,\\
\chi(z)&=&\epsilon^2\chi_2(z)
+\epsilon^4\chi_4(z)+\cdots,\\
f(z)&=&f_0(z)+\epsilon^2f_2(z)
+\epsilon^4f_4(z)+\cdots.
\end{eqnarray}
At zeroth order in $\epsilon$, the scalar field vanishes, $\psi_0=0$, and the metric function $\chi$ can be set to zero by an appropriate normalization of the time coordinate. Consequently, the equations of motion reduce to
\begin{eqnarray}
\phi_0''(z)&=&0,\\
f_0'(z)-\frac{f_0(z)}{z}
-\frac{\kappa^2e^\gamma}{2}z\phi_0'(z)^2
+\frac{3r_h^2}{z^3}&=&0.
\end{eqnarray}
Imposing the horizon conditions $\phi_0(1)=0$ and $f_0(1)=0$, together with the asymptotic boundary behavior of the gauge field, we obtain
\begin{eqnarray}
\phi_0(z)&=&\mu(1-z)
=\lambda r_h(1-z),
\qquad
\lambda\equiv\frac{\mu}{r_h}
=\frac{\rho}{r_h^2},\\
f_0(z)&=&\frac{r_h^2}{z^2}(1-z)
\left(1+z+z^2-bz^3\right),
\qquad
b\equiv\frac{\kappa^2\lambda^2e^\gamma}{2}.
\end{eqnarray}
Define the convenient function $h(z)\equiv\frac{z^2}{r_{h}^2}f(z)$, we then obtain its zeroth-order solution as
\begin{eqnarray}
    h_0(z)=(1-z)(1+z+z^2-bz^3).
\end{eqnarray}
This solution corresponds to a planar asymptotically AdS black hole in ModMax electrodynamics in the normal phase, where the scalar condensate vanishes. The Hawking temperature of this black hole solution is determined by the surface gravity and is given by
\begin{eqnarray}
T_H
=-\frac{f_z'(1)}{4\pi r_h}
=\frac{r_h}{4\pi}(3-b).
\label{eqn:hawking_temp}
\end{eqnarray}

\subsection{Critical temperature}
\label{subsec:temp}
The scaling dimensions of the condensation operators are related to the mass of the scalar field through $m^2l^2=\Delta(\Delta-3)$. Near the asymptotic AdS boundary, we introduce the following parametrization of the scalar field as
\begin{eqnarray}
\psi(z)=\frac{\langle\mathcal{O}_\Delta\rangle}{\sqrt{2}r_h^{\Delta}}
z^{\Delta}F(z),
\label{eqn:trial}
\end{eqnarray}
where $\langle\mathcal{O}_\Delta\rangle$ denotes the expectation value of the condensation operator, and $F(z)$ is a dimensionless function satisfying the boundary normalization condition $F(0)=1$. The factor $1/\sqrt{2}$ follows from our normalization convention for the scalar field. This parametrization separates the leading asymptotic behavior of the scalar field from its radial profile, allowing us to investigate the condensation process using the Sturm--Liouville variational method \cite{Sithe2010}.

Substituting Eq. \eqref{eqn:trial} into Eq. \eqref{eqn:psi}, and using the background solution obtained above, we arrive at the following differential equation for $F(z)$
\begin{eqnarray}
    F''(z)&+&\left[\frac{2\Delta-2}{z}+\frac{h'(z)}{h(z)}\right]F'(z)\nonumber\\
    &+&\left[\frac{\Delta(\Delta-3)[h(z)-1]}{z^2h(z)}+\frac{\Delta h'(z)}{zh(z)}+\frac{q^2\lambda^2(1-z)^2}{h(z)^2}\right]F(z)=0.
\end{eqnarray}

This equation can be recast into the Sturm--Liouville (SL) form
\begin{eqnarray}
    [T(z)F'(z)]'-P(z)F(z)+q^2\lambda^2 Q(z)F(z)=0,
\end{eqnarray}
where the coefficient functions are defined as
\begin{eqnarray}
    T(z)&=&z^{2\Delta-2}h(z),\label{eqn:Tz}\\
    P(z)&=&-\Delta(\Delta-3)z^{2\Delta-4}[h(z)-1]-\Delta z^{2\Delta-3}h'(z),\label{eqn:Pz}\\
    Q(z)&=&\frac{z^{2\Delta-2} (1-z)^2}{h(z)}.\label{eqn:Qz}
\end{eqnarray}
In the probe limit, $\kappa\rightarrow0$, the backreaction parameter vanishes, $b\rightarrow0$, and the background function reduces to $h(z)=1-z^3$. Consequently, the SL coefficient functions simplify to
\begin{eqnarray}
    T(z)&=&z^{2\Delta-2}\left(1-z^3\right),\\
    P(z)&=&\Delta^2 z^{2\Delta-1},\\
    Q(z)&=&\frac{z^{2\Delta-2}(1-z)}{1+z+z^2}.
\end{eqnarray}
The lowest eigenvalue of the SL problem can be estimated using the variational principle. Specifically, we minimize the following expression over suitable trial functions satisfying the required boundary conditions
\begin{eqnarray}
q^2\lambda^2=
\frac{\displaystyle\int_0^1
\left[T(z)F'(z)^2+P(z)F(z)^2\right]dz}
{\displaystyle\int_0^1Q(z)F(z)^2dz}.
\end{eqnarray}
For $\Delta=1$, we choose the trial function $F(z)=1-\alpha z^2$ which satisfies the boundary conditions $F(0)=1$ and $F'(0)=0$. Substituting this trial function into the expression, we obtain
\begin{eqnarray}
\lambda^2=\frac{6-6\alpha+10\alpha^2}
{2\sqrt{3}\pi-6\ln3
+4\left(\sqrt{3}\pi+3\ln 3-9\right)\alpha
+\left(12\ln3-13\right)\alpha^2}.
\end{eqnarray}
Minimizing this expression with respect to $\alpha$, we find
\begin{eqnarray}
\alpha_{\mathrm{min}}\approx0.239,\qquad
\lambda_c^2\approx1.268,
\qquad \lambda_c\approx1.126.
\end{eqnarray}
In the probe limit, the critical temperature is determined by
\begin{eqnarray}
T_c=\frac{3r_{hc}}{4\pi}
=\frac{3\sqrt{\rho}}{4\pi\sqrt{\lambda_c}}
\approx0.225\sqrt{\rho},
\end{eqnarray}
where we have used $\rho=\lambda_c r_{hc}^2$ at the critical point.

For $\Delta=2$, we adopt a different trial function, $F(z)=1-\alpha z$. Using the same variational procedure, we obtain
\begin{eqnarray}
\lambda^2=
\frac{-60+96\alpha-50\alpha^2}
{5\left[2\sqrt{3}\pi-18+6\ln 3
+\left(4\sqrt{3}\pi-8-12\ln 3\right)\alpha
+\left(13-12\ln 3\right)\alpha^2\right]}.
\end{eqnarray}
The minimum of this expression is attained at
\begin{eqnarray}
\alpha_{\mathrm{min}}\approx0.684,\qquad
\lambda_c^2\approx16.642,
\qquad \lambda_c\approx4.080.
\end{eqnarray}
Consequently, the critical temperature is
\begin{eqnarray}
T_c=\frac{3\sqrt{\rho}}{4\pi\sqrt{\lambda_c}}
\approx0.118\sqrt{\rho}.
\end{eqnarray}
These results show that, in the probe limit, the critical temperatures obtained in ModMax electrodynamics coincide with those of the corresponding holographic superconductor in standard Maxwell electrodynamics.

\begin{figure}[ht] 
  \centering
    \includegraphics[width=1.0\linewidth]{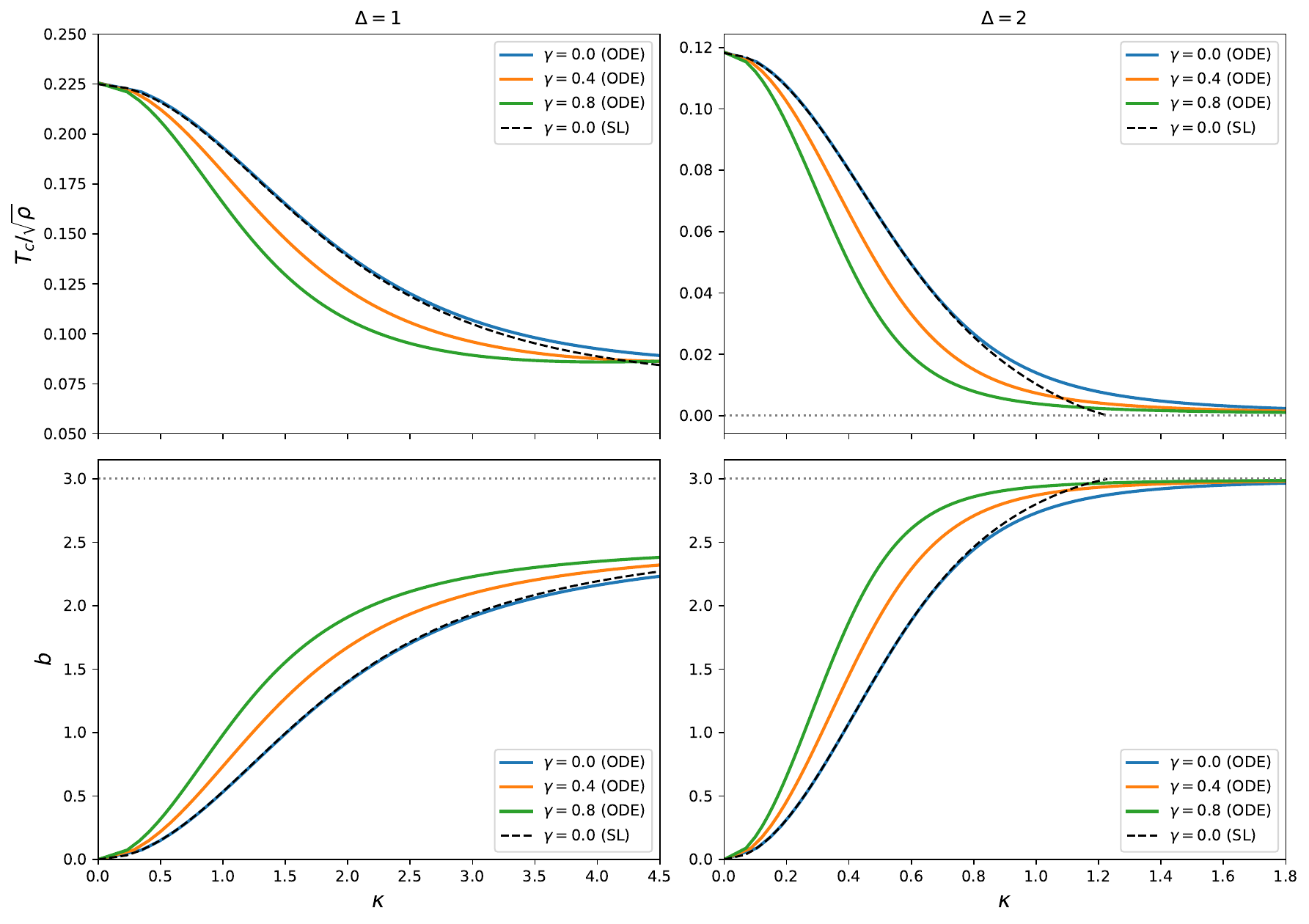}
  \caption{Critical temperature $T_c/\sqrt{\rho}$ (top panels) and parameter $b=\frac{\kappa^2\lambda^2e^\gamma}{2}$ (bottom panels) versus the backreaction parameter $\kappa$ for the $\Delta = 1$ channel (left) and the $\Delta = 2$ channel (right). The solid curves display numerical solutions. The dashed curves display approximation solutions using SL scheme.}
  \label{fig:Tc}
\end{figure}

To determine the critical temperature as a function of the gravitational backreaction parameter $\kappa$, the iterative SL scheme is commonly employed in the literature \cite{Shea2016,Ghga2016,Paji2012,Shey2017}. However, we find that this approximation can yield negative values of the critical temperature in the strong backreaction, which are physically inadmissible. This behavior indicates a limitation of the variational approximation in describing the system near the extremal black hole limit. Therefore, to obtain physical results and avoid such artificial predictions, we directly solve the coupled equations of motion using the shooting method.

Fig. (\ref{fig:Tc}) shows the dependence of the critical temperature on the gravitational backreaction parameter $\kappa$ for $\Delta=1$ and $\Delta=2$, respectively. The solid curves represent the numerical solutions obtained by directly solving the scalar field equation, while the black dashed curves correspond to the SL approximation for $\gamma=0$. The lower panels display the corresponding behavior of the parameter $b$, which characterizes the backreaction of the electromagnetic field on the black-hole geometry.

For both quantizations, the critical temperature decreases monotonically with increasing $\kappa$, indicating that backreaction suppresses the superconducting instability. Furthermore, increasing the ModMax parameter $\gamma$ leads to a further reduction in the critical temperature. This behavior can be understood from the dependence of the background parameter $b$ on $\gamma$, namely $b=\kappa^2\lambda_c^2e^\gamma/2$. A larger value of $\gamma$ generally increases $b$ at fixed $\kappa$, thereby driving the black hole geometry closer to its extremal configuration.

We also observe a significant difference between the two quantizations. For $\Delta=1$, the critical temperature decreases relatively slowly and remains positive throughout the parameter range considered. In contrast, the $\Delta=2$ branch exhibits a much stronger suppression, with the corresponding black hole geometry approaching the extremal limit within the plotted range. These results suggest that the superconducting instability associated with $\Delta=2$ is more sensitive to gravitational backreaction in the present model.

We further compare the direct numerical solutions with the SL approximation at $\gamma=0$. The two methods exhibit good agreement in the weak- and moderate-backreaction regimes, particularly for $\Delta=1$. However, their discrepancy becomes more pronounced at stronger backreaction for $\Delta=2$. In this regime, the SL approximation predicts that the parameter $b$ reaches and subsequently exceeds the extremal value $b=3$, resulting in an apparent negative critical temperature.

The discrepancy near extremality indicates that the simple one parameter trial function may not adequately capture the scalar field profile in the strong backreaction. A more accurate variational approximation, involving additional parameters or a more suitable trial function ansatz, is required to improve the agreement with the direct numerical results.

\subsection{Critical exponent}
\label{subsec:condens}
To determine the behavior of the condensate near the critical temperature $T_c$, we use the expansion of the fields with respect to the small parameter $\epsilon\equiv \langle\mathcal{O}_\Delta\rangle$. By expanding the gauge field as $\phi(z)\approx \phi_{0}(z)+\epsilon^2 \phi_{2}(z)$, where the zeroth-order solution is $\phi_{0}(z)=\lambda r_{h} (1-z)$, we can isolate the $\mathcal{O}(\epsilon^2)$ contribution to the gauge field's equation of motion.

Substituting this expansion, along with the near critical scalar field ansatz \eqref{eqn:trial}, into the gauge equation \eqref{eqn:phi}, we obtain
\begin{eqnarray}
    \phi_2''(z)=\frac{q^2e^{-\gamma}\lambda r_{h}z^{2\Delta-2}F(z)^2(1-z)}{r_{h}^{2\Delta}h(z)}.
\end{eqnarray}
For horizon regularity, $\phi_2(1)=0$. In addition, $\phi_2'(0)=0$ holds $\rho$ fixed. With $\phi_2''(z)>0$, $\phi_2'(0)=0$, and $\phi_2(1)=0$, we can deduce that $\phi_2(z)<0$ on $(0,1).$

The scalar equation in Sturm-Liouville form is
\begin{eqnarray}
    -[T(z)F'(z)]'+P(z)F(z)=q^2 W(z)F(z),
\end{eqnarray}
where $W(z)\equiv K(z)\phi(z)^2$ with $K(z)=z^{2\Delta-2}/h(z)$. Using the expansion of the gauge field, we have
\begin{eqnarray}
    W\approx K\left(\phi_0+\epsilon^2\phi_2\right)^2\approx \lambda^2 Q + 2K\epsilon^2 \phi_2 + \mathcal{O}(\epsilon^2).
\end{eqnarray}
We find that $\delta S=2K\epsilon^2 \phi_2 <0$. We have two equations: the unperturbed one at $\lambda_c$ with solution $F$, and the perturbed one at $\lambda$ with solution $\tilde{F}=F+\delta F$. Define $L[F]\equiv \left(TF'\right)'-PF$, we write the two equations as
\begin{eqnarray}
    L[F]+q^2 \lambda_{c}^2QF&=&0,\label{eqn:critical}\\
    L[\tilde{F}]+q^2(\lambda^2Q+\delta S)\tilde{F}&=&0.\label{eqn:near_critical}
\end{eqnarray}
Multiply \eqref{eqn:near_critical} by $F$ and \eqref{eqn:critical} by $\tilde{F}$, subtract, and integrate over $(0,1)$, we have
\begin{eqnarray}
    \int_{0}^{1}\left(FL[\tilde{F}]-\tilde{F}L[F]\right)dz+q^2\int_{0}^{1}F\tilde{F}\left[\left(\lambda^2-\lambda_{c}^2\right)Q+\delta S\right]dz=0.
\end{eqnarray}
The first integral is a pure boundary term, $\left[T\left(F\tilde{F}'-\tilde{F}F'\right)\right]_{0}^{1}$. It vanishes at both endpoints due to the regularity conditions at the horizon and the appropriate boundary conditions at the asymptotic AdS boundary. Consequently, retaining only the leading order terms in $\epsilon$, we obtain
\begin{eqnarray}
    \lambda^2-\lambda_{c}^2=-\frac{\int_{0}^{1}\delta S F^2 dz}{\int_{0}^{1}QF^2dz}=2\epsilon^2 J, \text{ with } J\equiv-\frac{\int_{0}^{1}K\phi_{2}F^2 dz}{\int_{0}^{1}QF^2dz}>0.\label{eqn:deltaL}
\end{eqnarray}
From \eqref{eqn:hawking_temp}, we obtain
\begin{eqnarray}
    T_c - T\propto \lambda^2 - \lambda_{c}^2.\label{eqn:deltaT}
\end{eqnarray}
Combine (\ref{eqn:deltaL}) and \eqref{eqn:deltaT}, we deduce the critical exponent equation
\begin{eqnarray}
    \mathcal{O}_\Delta\equiv\epsilon\propto \sqrt{1-\frac{T}{T_c}}.
\end{eqnarray}
Therefore, the critical exponent associated with the condensation operator is $\beta=1/2$, which is the characteristic mean field value. Within the present classical holographic framework, this critical exponent is independent of the ModMax nonlinear electrodynamics parameter $\gamma$.

\section{Electromagnetic response}
\label{sec:conductivity}

\subsection{Homogeneous optical conductivity}

We compute the retarded response of the boundary electric current to a spatially homogeneous electric field. 
The background must satisfy a source free scalar boundary condition in the chosen quantization. The conductivity is evaluated on the full background at the desired temperature, rather than on the normal phase geometry alone.

We introduce a small perturbation of $A_x$ and $g_{tx}$ as
\begin{eqnarray}
     \delta A_x=a_x(r)e^{-i\omega t},\qquad
 \delta g_{tx}=h_{tx}(r)e^{-i\omega t}.
\end{eqnarray}

On the purely electric background,
\begin{eqnarray}
     S=\tfrac12e^\chi\phi'^2>0,\qquad P=0,\qquad
 \mathcal L_S=e^\gamma,\qquad \mathcal L_P=0.
\end{eqnarray}

The gauge fluctuation, therefore, has a Maxwell kinetic term multiplied by \(e^\gamma\), although the condensate and gravitational response still affect its dynamics. Linearization gives
\begin{eqnarray}
    a_x''+\left(\frac{f'}f-\frac{\chi'}2\right)a_x'
 +\left(\frac{\omega^2e^\chi}{f^2}-\frac{2q^2e^{-\gamma}\psi^2}{f}\right)a_x
 +\frac{e^\chi\phi'}f\left(h_{tx}'-\frac{2h_{tx}}r\right)=0.
 \label{eq:coupled}
\end{eqnarray}

For nonzero frequency, the radial Einstein constraint is
\begin{eqnarray}
    h_{tx}'-\frac{2h_{tx}}r=-2\kappa^2e^\gamma\phi'a_x.
 \label{eq:constraint}
\end{eqnarray}

Eliminating the metric fluctuation yields the exact homogeneous equation
\begin{eqnarray}
    a_x''+\left(\frac{f'}f-\frac{\chi'}2\right)a_x'
 +\left[\frac{\omega^2e^\chi}{f^2}-\frac{2q^2e^{-\gamma}\psi^2}{f}
 -\frac{2\kappa^2e^{\gamma+\chi}\phi'^2}{f}\right]a_x=0.
 \label{eq:master}
\end{eqnarray}

The zero-frequency response is defined by the retarded $\omega\to0$ limit. The final term accounts for the coupling between the electric current and momentum. Eq. \eqref{eq:master} reduces to the standard Maxwell-scalar equation at $\gamma=0$ and loses the explicit metric mixing term in the probe limit $\kappa\to0$.

For numerical calculation, we use the coordinates $z=r_h/r$ and $\widehat\omega=\omega/r_h$ which give
\begin{eqnarray}
    a''+\left(\frac{h'}h-\frac{\chi'}2\right)a'
 +\left[\frac{\widehat\omega^2e^\chi}{h^2}
 -\frac{2q^2e^{-\gamma}\psi^2}{z^2h}
 -\frac{2\kappa^2e^{\gamma+\chi}z^2\phi'^2}{h}\right]a=0.
 \label{eq:zmaster}
\end{eqnarray}

Here $h(0)=1$, h(1)=0, and
\begin{eqnarray}
    \frac{T}{r_h}=-\frac{h'(1)e^{-\chi(1)/2}}{4\pi}.
\end{eqnarray}

At the horizon, we impose the ingoing boundary condition as
\begin{eqnarray}
    a(z)=(1-z)^{-i\omega/(4\pi T)}F(z),
 \label{eq:ingoing}
\end{eqnarray}

where $F(z)$ is regular at $z=1$. Its normalization can be fixed by $F(1)=1$. The horizon derivative of $F$ is fixed by the regularized differential equation, not chosen independently. In particular,
\begin{eqnarray}
    \frac{a'(z)}{a(z)}=\frac{i\omega}{4\pi T(1-z)}+\mathcal{O}(1).
\end{eqnarray}

Near the AdS boundary,
\begin{eqnarray}
    a_x(r)=a^{(0)}+\frac{a^{(1)}}r+\mathcal{O}(r^{-2}),\qquad
 a(z)=A^{(0)}+A^{(1)}z+\mathcal{O}(z^2),
\end{eqnarray}

with $a^{(0)}=A^{(0)}$ and $a^{(1)}=r_h A^{(1)}$. With a vanishing boundary metric source, the current follows from the radial canonical momentum,
\begin{eqnarray}
    \langle J_x\rangle=-\lim_{r\to\infty}\sqrt{-g}\,\delta G^{rx}
 =e^\gamma a^{(1)}.
\end{eqnarray}

The applied field is $E_x=i\omega a^{(0)}$. Consequently, in the standard scheme without additional finite contact terms,
\begin{eqnarray}
     \sigma(\omega)=-\frac{i e^\gamma}{\omega}\frac{a^{(1)}}{a^{(0)}}
 =-\frac{i e^\gamma}{\widehat\omega}\frac{A^{(1)}}{A^{(0)}}.
 \label{eq:sigma}
\end{eqnarray}

We define $\widehat\sigma=e^{-\gamma}\sigma$ when comparing spectra with a common ultraviolet normalization. Then
\begin{eqnarray}
    \lim_{\omega\to\infty}\sigma(\omega)=e^\gamma,\qquad
 \lim_{\omega\to\infty}\widehat\sigma(\omega)=1.
\end{eqnarray}

For the same action convention, the background charge density is
\begin{eqnarray}
    \mathcal Q\equiv\langle J^t\rangle
 =\lim_{r\to\infty}r^2e^{\gamma+\chi/2}\phi'(r)=e^\gamma\rho.
\end{eqnarray}

Thus changing $\gamma$ alters the normalization of the conserved charge current even when the asymptotic gauge falloff $\rho$ is held fixed.

Introducing the tortoise coordinate $r_*$, defined by $dr_*/dr=e^{\chi/2}/f$, the homogeneous equation admits a useful scattering representation as
\begin{eqnarray}
    \frac{d^2a_x}{dr_*^2}+[\omega^2-V(r)]a_x=0,\qquad
 V(r)=2q^2e^{-\gamma}f e^{-\chi}\psi^2
       +2\kappa^2e^\gamma f\phi'^2.\label{eqn:barier}
\end{eqnarray}

Here, $V(r)$ plays the role of an effective potential governing the propagation of the transverse gauge field perturbation. For a regular, nonextremal black hole horizon, the background fields remain finite at $r=r_h$, while $f(r_h)=0$. Consequently, the effective potential vanishes at the horizon, $V(r_h)=0$.

For real, positive frequencies $\omega$, the fluctuation equation admits a conserved radial flux, which can be expressed as
\begin{eqnarray}
    \mathcal F=e^\gamma f e^{-\chi/2}\operatorname{Im}(a_x^*a_x').
\end{eqnarray}

Since the effective potential is real, this flux is independent of the radial coordinate. Imposing the ingoing wave boundary condition at the horizon,
\begin{eqnarray}
    a_x(r)\sim a_h e^{-i\omega r_*},
\end{eqnarray}

we obtain the horizon flux
\begin{eqnarray}
    \mathcal{F}_h=-e^\gamma\omega |a_h|^2.
\end{eqnarray}

On the other hand, evaluating the conserved flux at the asymptotic AdS boundary and using the boundary definition of the optical conductivity, we find
\begin{eqnarray}
    \mathcal{F}_{\infty}
=-\omega |a^{(0)}|^2\operatorname{Re}\sigma.
\end{eqnarray}

Equating the horizon and boundary fluxes gives
\begin{eqnarray}
    \operatorname{Re}\sigma
=e^\gamma\frac{|a_h|^2}{|a^{(0)}|^2}
\geq 0.
\label{eq:flux}
\end{eqnarray}

This relation demonstrates that the real part of the optical conductivity is non-negative, as expected for a physically consistent dissipative response.

It is also important to distinguish the low-frequency behavior of the regular part of the conductivity from the zero-frequency delta function. We investigate numerically whether a hard gap develops in the optical conductivity and how the corresponding gap ratio depends on the ModMax parameter $\gamma$ in Section \ref{sec:numerical}.

For the purely electric background, the homogeneous sector also admits a useful field redefinition
\begin{eqnarray}
    \widetilde A_\mu=e^{\gamma/2}A_\mu,\qquad
\widetilde q=q e^{-\gamma/2},\qquad
\widetilde\mu=e^{\gamma/2}\mu,\qquad
\widetilde{\mathcal Q}=e^{\gamma/2}\rho,\qquad
\widetilde\sigma=e^{-\gamma}\sigma.
\label{eqn:scale_field}
\end{eqnarray}

Under this transformation, the homogeneous electric sector is equivalent to the corresponding Maxwell-scalar theory, expressed in terms of the redefined gauge field, charge, and boundary sources. This equivalence provides a useful consistency check for the homogeneous optical response. However, it does not eliminate the effects of ModMax nonlinear electrodynamics at finite momentum, where additional electromagnetic field invariants can contribute to the fluctuation equations.

\subsection{\label{sec:momentum} Finite-momentum transverse response}

Finite-momentum transverse response measures how the system responds to an electric field that varies in space, with the induced current perpendicular to the direction of that variation. It probes spatial structure and shear dynamics that are absent from homogeneous optical conductivity \cite{Kost2005,Amka2009}. 

For completeness, consider $e^{-i\omega t+iky}$ perturbations and define
$H_t=\delta g_{tx}/r^2$, $H_y=\delta g_{yx}/r^2$. Now the magnetic perturbation activates $\delta P$, and then $\delta \mathcal{L}_P$
\begin{eqnarray}
    \delta P=-\frac{e^{\chi/2}\phi'}{r^2}\delta F_{yx},\qquad
 \delta\mathcal L_P=\frac{\sinh\gamma}{S}\delta P,
\end{eqnarray}
so that the ModMax tensor perturbations are defined by 
\begin{eqnarray}
    \delta G^{tx}=e^\gamma\delta F^{tx},\qquad
 \delta G^{rx}=e^\gamma\delta F^{rx},\qquad
 \delta G^{yx}=e^{-\gamma}\delta F^{yx}.
\end{eqnarray}

Set $C=2\kappa^2e^\gamma$ and $Z=kH_t+\omega H_y$. A convenient coupled formulation is
\begin{eqnarray}
a_x''+\left(\frac{f'}f-\frac{\chi'}2\right)a_x'
 +\left(\frac{\omega^2e^\chi}{f^2}-\frac{e^{-2\gamma}k^2}{r^2f}
 -\frac{2q^2e^{-\gamma}\psi^2}f\right)a_x
 +\frac{e^\chi r^2\phi'}fH_t'&=&0,\\
\omega e^\chi\left(H_t'+\frac{C\phi'a_x}{r^2}\right)+\frac{kf}{r^2}H_y'&=&0,\label{eq:finiteconstraint}\\
\left[r^4e^{\chi/2}\left(H_t'+\frac{C\phi'a_x}{r^2}\right)\right]'
 -\frac{kr^2e^{\chi/2}}fZ&=&0,\label{eq:finitet}\\
\left(r^2fe^{-\chi/2}H_y'\right)'
 +\frac{\omega r^2e^{\chi/2}}fZ&=&0.\label{eq:finitey}
\end{eqnarray}
The factor $e^{-2\gamma}k^2$ reflects the extraordinary electromagnetic characteristic on an electric background, consistent with ModMax birefringence \cite{Band2020}. Indeed, defining
\begin{eqnarray}
    \Pi=r^4e^{\chi/2}\left(H_t'+\frac{C\phi'a_x}{r^2}\right),
\end{eqnarray}
and eliminating the metric amplitudes for $k\ne0$ gives
\begin{eqnarray}
a_x''+\left(\frac{f'}f-\frac{\chi'}2\right)a_x'
 +\left[\frac{\omega^2e^\chi}{f^2}-\frac{e^{-2\gamma}k^2}{r^2f}
 -\frac{2q^2e^{-\gamma}\psi^2}f-\frac{C e^\chi\phi'^2}f\right]a_x
 +\frac{e^{\chi/2}\phi'}{r^2f}\Pi=0,\label{eqn:finte_k1}\\
 \left(\frac{fe^{-\chi/2}}{r^2}\Pi'\right)'
 +\left(\frac{\omega^2e^\chi}{f}-\frac{k^2}{r^2}\right)
 \frac{e^{-\chi/2}}{r^2}\Pi
 =-\frac{Ck^2\phi'}{r^2}a_x.\label{eqn:finite_k2}
\end{eqnarray}
At $k=0$, $\omega\ne0$, the original constraint fixes $\Pi=0$, recovering Eq. \eqref{eq:master}. In the probe limit a source free retarded gravitational perturbation may be set to zero. A homogeneous shear equation alone does not force every possible shear solution to vanish. At finite $k$ and backreaction, impose ingoing conditions on both physical modes and combine independent solutions to set all boundary metric sources to zero. The resulting conductivity, $\sigma_T(\omega,k)$, describes a transverse nonlocal response. Its $k=0$ limit is the optical conductivity.

\subsection{\label{sec:numerical}Numerical solutions}

\begin{figure}[ht]
  
  \centering
    \includegraphics[width=1.0\linewidth]{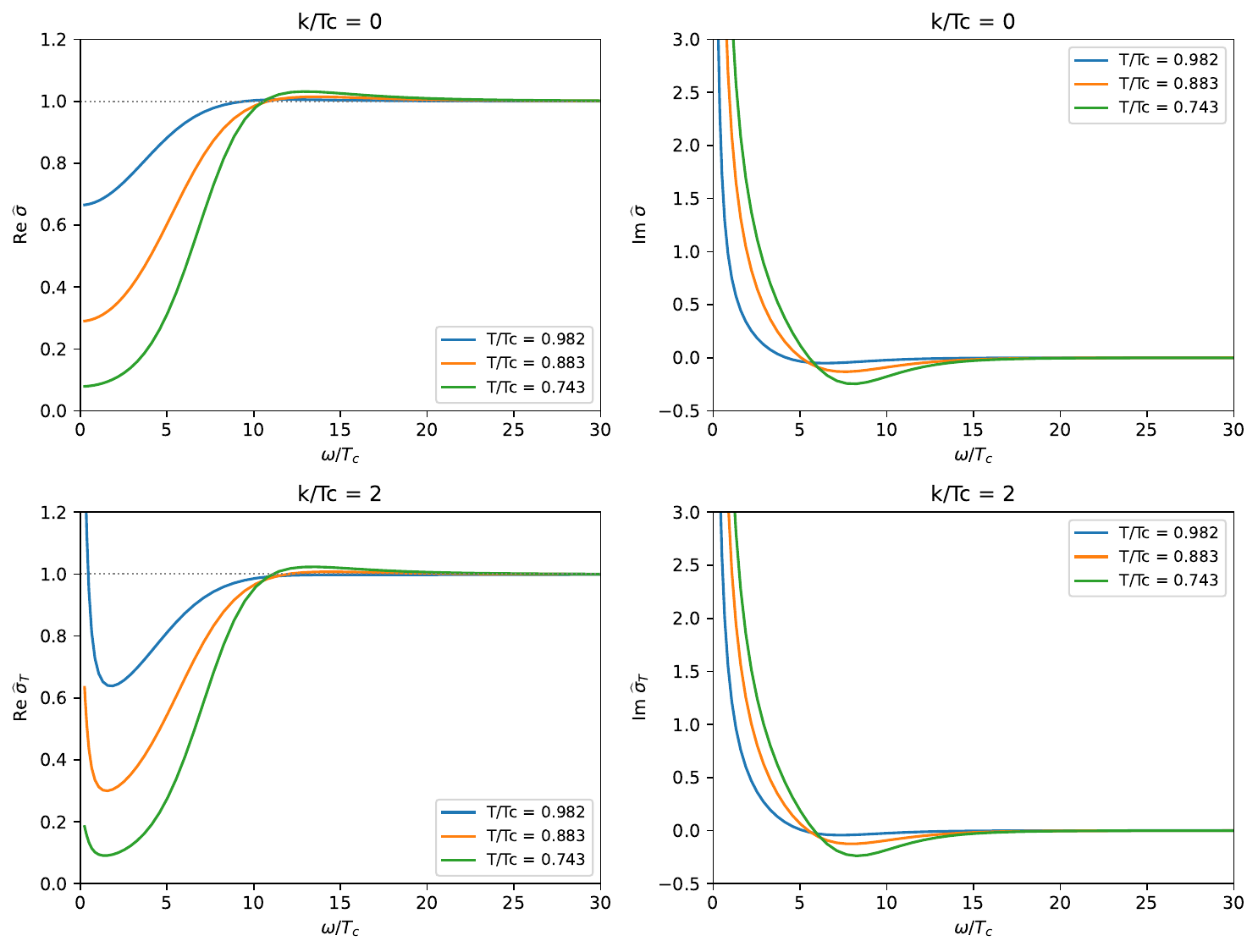}
  
  \caption{Normalized real (left) and imaginary (right) parts of the conductivity $\hat{\sigma} = e^{-\gamma}\sigma$ as a function of $\omega/T_c$ for $\gamma = 0.2$, $\kappa = 0.1$, and $\Delta = 2$ at $T/T_c = 0.982$, $0.883$, and $0.743$. Top panels: homogeneous optical conductivity ($k/T_c = 0$) showing gap opening in $\operatorname{Re}\hat{\sigma}$, the normalized ultraviolet limit $\hat{\sigma} \to 1$ (dotted line), and the low-frequency $1/\omega$ pole in $\operatorname{Im}\hat{\sigma}$. Bottom panels: finite-momentum transverse response ($k/T_c = 2$) computed from the coupled $(a_x, \Pi)$ system in Eqs. (\ref{eqn:finte_k1}) and (\ref{eqn:finite_k2}), exhibiting the broadened low-frequency normal-fluid shear peak in $\operatorname{Re}\hat{\sigma}_T$ (which weakens as the condensate grows) and the static magnetic enhancement of $\operatorname{Im}\hat{\sigma}_T$.}
  \label{fig:sigma_T}
\end{figure}

Fig. (\ref{fig:sigma_T}) compares the normalized homogeneous optical conductivity $\hat{\sigma}(\omega) = e^{-\gamma}\sigma(\omega)$ at $k/T_c = 0$ with the finite-momentum transverse response $\hat{\sigma}_T(\omega, k)$ at $k/T_c = 2$ for $\gamma = 0.2$, $\kappa = 0.1$, and $\Delta = 2$ across three temperatures below the critical point, $T/T_c = 0.982$, $0.883$, and $0.743$. In the homogeneous channel, lowering the temperature progressively depletes the low-frequency spectral weight in $\operatorname{Re}\hat{\sigma}(\omega)$ which drops from about $0.67$ at $T/T_c = 0.982$ to $0.29$ at $T/T_c = 0.883$ and $0.08$ at $T/T_c = 0.743$ while developing a small overshoot above unity near $\omega/T_c \approx 13$ before relaxing smoothly to the ultraviolet plateau $\lim_{\omega\to\infty}\hat{\sigma}(\omega) = 1$. Simultaneously, $\operatorname{Im}\hat{\sigma}(\omega)$ displays a $1/\omega$ pole as $\omega \to 0$ whose residue increases as the condensate grows, accompanied by a minimum around $\omega/T_c \approx 8$ at $T/T_c = 0.743$ marking the onset of the strongly coupled gap. Notably, an appreciable $1/\omega$ pole is already present at $T/T_c = 0.982$ because gravitational backreaction preserves translational invariance and introduces a normal-state momentum conservation contribution to the zero-frequency pole weight \cite{Hahe2008}. Switching on finite spatial momentum ($k/T_c = 2$) directly separates this normal-fluid response from the superfluid condensate: coupling $a_x$ to the gravitational shear sector $\Pi$ in Eqs.(\ref{eqn:finte_k1}-\ref{eqn:finite_k2}) broadens the momentum conservation delta function into a prominent low-frequency peak below $\omega/T_c \approx 1.8$. As the temperature is reduced and normal charge condenses into the superfluid, this broadened low-frequency peak is strongly suppressed and separated from the gapped continuum by a clear local minimum near $\omega/T_c \approx 1.5 - 1.8$. At intermediate frequencies ($\omega/T_c \approx 10 - 15$), $\operatorname{Re}\hat{\sigma}_T$ sits slightly below the $k = 0$ curves before converging to unity. Finally, $\operatorname{Im}\hat{\sigma}_T(\omega, k)$ retains its low-frequency $1/\omega$ divergence with a nearly temperature-independent upward shift across all three temperatures relative to $k/T_c = 0$, reflecting the static transverse magnetic screening contribution \cite{Naok2022}.

\begin{figure}[ht]
  
  \centering
    \includegraphics[width=1.0\linewidth]{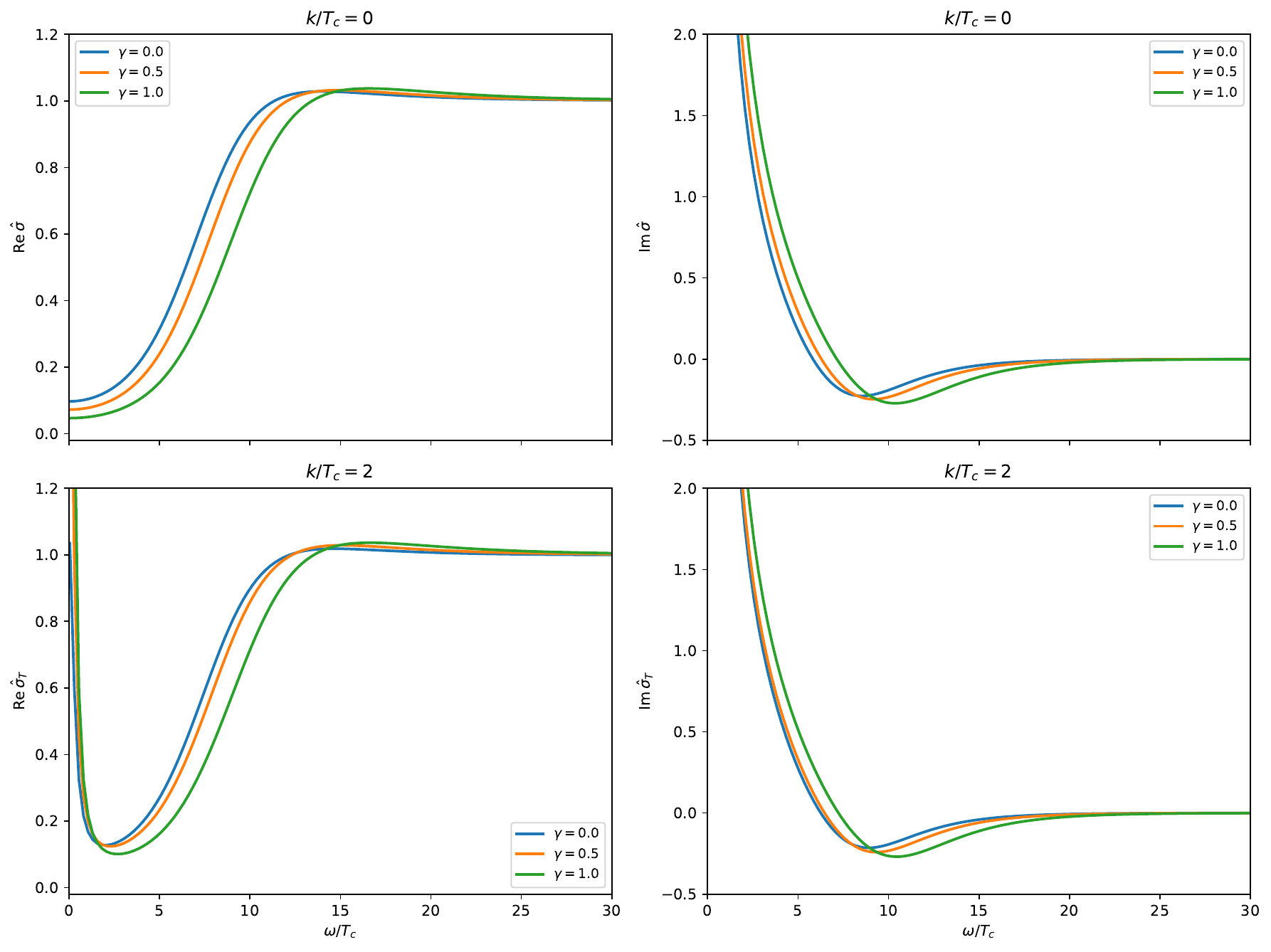}
  
  \caption{Normalized real (left) and imaginary (right) parts of the conductivity $\hat{\sigma} = e^{-\gamma}\sigma$ as a function of $\omega/T_c$ for $\Delta=2$, $\kappa=0.2$, and $\gamma = 0, 0.5$, and $1$ at $T/T_c = 0.8$. Top panels show homogeneous optical conductivity ($k/T_c = 0$). Bottom panels show finite-momentum transverse response ($k/T_c = 2$).}
  \label{fig:sigma_g}
\end{figure}

Fig. (\ref{fig:sigma_g}) displays effects of $\gamma$ on the holographic conductivity at $T/T_c = 0.8$. In the top-left panel, increasing $\gamma$ systematically suppresses the low-frequency conductivity while shifting the gap edge rightward. Above the gap, all three curves display a small overshoot peaking at $\approx 1.03 - 1.04$ between $\omega/T_c \approx 14$ and $17$ before relaxing to the normalized ultraviolet plateau. In the top-right panel, larger $\gamma$ increases the low-frequency $1/\omega$ pole amplitude and shifts the negative minimum rightward and slightly deeper. Because the homogeneous electric branch obeys the field-redefinition equivalence in Eq. (\ref{eqn:scale_field}), increasing $\gamma$ at fixed $\kappa \neq 0$ acts like strengthening the effective gravitational backreaction $\kappa_{\text{eff}} = \kappa e^{\gamma/2}$ in both the background metric parameter $b = \frac{1}{2}\kappa^2\lambda^2 e^\gamma$ and the electric backreaction barrier $2\kappa^2 e^\gamma f \phi'^2$ in Eq. (\ref{eqn:barier}). Stronger effective backreaction lowers $T_c/\sqrt{\rho}$, which stretches the dimensionless frequency axis $\omega/T_c$ rightward and deepens the low-frequency suppression at fixed $T/T_c$.

In the bottom-left panel, turning on $k/T_c = 2$ produces a sharp low-frequency peak below $\omega/T_c \approx 2$, followed by a distinct local minimum before rising into the gapped continuum. As $\gamma$ increases, this local minimum shifts slightly rightward and deepens from $\operatorname{Re}\hat{\sigma}_T \approx 0.13$ to $\operatorname{Re}\hat{\sigma}_T \approx 0.10$, while the green ($\gamma = 1.0$) curve rises steepest on the low-$\omega$ side.

\section{\label{sec:conclu} Conclusions}
In this work, we have investigated holographic superconductivity in ModMax nonlinear electrodynamics, taking into account gravitational backreaction. By considering a purely electric background, we have analyzed the effects of the ModMax parameter $\gamma$ and the backreaction parameter $\kappa$ on the superconducting phase transition and electromagnetic response.

We first investigated the critical temperature for the two possible quantizations of the scalar operator, corresponding to $\Delta=1$ and $\Delta=2$. Using the Sturm--Liouville variational method and direct numerical integration of the equations of motion, we found that the critical temperature decreases monotonically with increasing backreaction. Furthermore, increasing the ModMax parameter leads to an additional suppression of the superconducting instability. Our comparison between the Sturm--Liouville and direct numerical method shows good agreement in the weak- and moderate-backreaction regimes. However, the variational approximation becomes less reliable near the extremal black hole, particularly for $\Delta=2$, where it can produce unphysical negative temperatures. Furthermore, a perturbative analysis near the critical temperature shows that the condensate follows the mean field scaling law, $\langle\mathcal{O}_\Delta\rangle\propto(1-T/T_c)^{1/2}$, with the critical exponent $\beta=1/2$, independent of the ModMax parameter.

We examined the optical conductivity of the holographic superconductor. For homogeneous perturbations, we demonstrated that the ModMax gauge sector can be mapped to the Maxwell theory through an appropriate field redefinition involving the gauge field, charge, and boundary sources. This establishes an equivalence between the homogeneous optical responses of the two theories. Nevertheless, this equivalence does not extend straightforwardly to finite-momentum perturbations, for which the electromagnetic pseudoscalar invariant contributes to the quadratic fluctuation dynamics. We therefore investigated the finite-momentum transverse response to identify effects that cannot be removed by the homogeneous field redefinition.

Our numerical results show that introducing finite spatial momentum transforms the sharp zero-frequency contribution associated with momentum conservation into a pronounced low-frequency peak. Moreover, the imaginary part of the optical conductivity retains its low-frequency divergence while exhibiting an upward shift. This behavior is associated with the static transverse magnetic screening response and its ModMax-dependent contribution.


\begin{thebibliography}{99}

\bibitem{Malda1998} J. M. Maldacena, Adv. Theor. Math. Phys. 2, 231 (1998).
\bibitem{Haho2008} S. A. Hartnoll, C. P. Herzog, and G. T. Horowitz, Phys. Rev. Lett. 101, 031601 (2008).
\bibitem{Hahe2008} S. A. Hartnoll, C. P. Herzog, and G. T. Horowitz, JHEP 0812, 015 (2008).
\bibitem{Horo2009} G. T. Horowitz and M. M. Roberts, J. High Energ. Phys. 0911, 015 (2009).
\bibitem{Herz2010} C. P. Herzog, Phys. Rev. D 81, 126009 (2010).
\bibitem{Flpp2011} R. Flauger, E. Pajer, and S. Papanikolaou, Phys. Rev. D 83, 064009 (2011).
\bibitem{Mops2009} M. Montull, A. Pomarol, and P. J. Silva, Phys. Rev. Lett. 103, 091601 (2009).
\bibitem{Chen2010} J. W. Chen et al., Phys. Rev. D 81, 106008 (2010).
\bibitem{Nirt2010} T. Nishioka, S. Ryu, and T. Takayanagi, J. High Energ. Phys. 2010, 131 (2010).
\bibitem{Sian2010} M. Siani, J. High Energ. Phys. 2010, 35 (2010). 
\bibitem{Qiao2020} X. Qiao et al., Physics Letters B, 811, 135864 (2020).

\bibitem{Manao2009} K. Maeda, M. Natsuume, and T. Okamura, Phys. Rev. D 79, 126004 (2009).
\bibitem{Naok2022} M. Natsuume, T. Okamura, Phys. Rev. D 106, 086005 (2022).
\bibitem{Fgro2010} S. Franco, A. García-García, and D. Rodríguez-Gómez, J. High Energ. Phys. 2010, 92 (2010).
\bibitem{Wahl2020} Y. Q. Wang, T. T. Hu, Y. X. Liu et al., J. High Energ. Phys. 2020, 13 (2020).
\bibitem{Xuwq2024} Y. Xu, D. Wang, and Q. Pan, Phys. Rev. D 110, 046003 (2024).
\bibitem{Swve2022} L. Sword and D. Vegh, J. High Energ. Phys. 2022, 135 (2022).
\bibitem{Luwumi2020} J. W. Lu, Y. B. Wu, L. G. Mi et al., Eur. Phys. J. C 80, 605 (2020).
\bibitem{Rai2015} R. G. Cai et al., Sci. China Phys. Mech. Astron. 58(6):060401, 1–46 (2015).

\bibitem{Jich2010} J. Jing and S. Chen, Phys. Lett. B, 686, 68 (2010).
\bibitem{Garo2012} S. Gangopadhyay and D. Roychowdhury, J. High Energ. Phys. 2012, 2 (2012).
\bibitem{Shea2016} A. Sheykhi and F. Shaker, Phys. Lett. B, 754, 281-287 (2016).
\bibitem{Yaji2013} W. Yao and J. Jing, J. High Energ. Phys. 2013, 101 (2013).
\bibitem{Ghga2016} D. Ghorai and S. Gangopadhyay, Eur. Phys. J. C 76, 146 (2016).
\bibitem{Rous2024} A. Roussev, Eur. Phys. J. C 84, 183 (2024).

\bibitem{Jing2016} J. Jing et al., Class. Quantum Grav. 33, 025001 (2016).
\bibitem{Jipa2011} J. Jing, Q. Pan, and S. Chen, J. High Energ. Phys. 2011, 45 (2011).
\bibitem{Assh2020} D. H. Asl and A. Sheykhi, Phys. Rev. D 101, 026012 (2020).

\bibitem{Zhay2024} W. Zhang, B. Yang and W. Yao, Annals of Physics 469, 169751 (2024).
\bibitem{Shas2018} A. Sheykhi, D. H. Asl, A. Dehyadegari, Phys. Lett. B, 781, 139-154 (2018).
\bibitem{Yaya2021} W. Yao, Q. Yang, X. Liu et al., Eur. Phys. J. C 81, 355 (2021).

\bibitem{Hung2025} T. N. Hung and P. V. Ky, Eur. Phys. J. C 85, 841 (2025).
\bibitem{Chen2026} R. Q. Chen, H. Zeng, and Z. Y. Nie, Eur. Phys. J. C 86, 1286 (2026).

\bibitem{Band2020} I. Bandos et al., Phys. Rev. D 102, 121703(R) (2020).
\bibitem{Krug2021} S.I. Kruglov, Phys. Lett. B, 822, 136633 (2021).

\bibitem{Brei1982} P. Breitenlohner, D. Z. Freedman, Phys. Lett. B 115, 3 (1982).

\bibitem{Paji2012} Q. Pan, J. Jing, B. Wang et al., J. High Energ. Phys. 2012, 87 (2012).

\bibitem{Shey2017} A. Sheykhi and F. Shaker, Int. J. Mod. Phys. D 26, 06, 1750050 (2017).

\bibitem{Sithe2010} G. Siopsis and J. Therrien, J., J. High Energ. Phys. 2010, 13 (2010).
\bibitem{Kost2005} P. K. Kovtun and A. O. Starinets, Phys. Rev. D 72, 086009 (2005).
\bibitem{Amka2009} I. Amado, M. Kaminski, and K. Landsteiner, J. High Energ. Phys. 0905, 021 (2009).
\end{thebibliography}
\end{document}